# Mitigating Pump Leakage and Mode Mismatch in SM-(5+1)x1 Combiners using Fluorine-Doped Capillaries and In-Situ Core Expansion

Jakub Bogusławski, Olga Szewczyk, Alicja Szostak, Szymon Matczak, Dorota Stachowiak

***Abstract*—Fabricating single-mode (SM) end-pump combiners with conventional pure-silica capillaries for coupling to a 125 µm double-clad fiber is constrained by a trade-off between mode field diameter enlargement at high taper ratios ($TR$) and pump wall leakage at moderate $TR$. This results in an impractically narrow fabrication tolerance window. Conventional fabrication requires sub-micron precision to avoid modal degradation, severely limiting manufacturing efficiency. Here, we demonstrate an SM-(5+1)x1 combiner utilizing a 0.3 wt% fluorine-doped capillary integrated with dynamic, in-situ thermally expanded core adaptation on a three-electrode arc system. The depressed-index barrier ($\Delta n<0$) suppressed pump leakage in moderate tapering regimes, stabilizing pump transmission at 85–88.5% across an optimal internal bundle diameter range of 95–110 µm. Simultaneously, the adaptive in-situ core expansion compensated for mode mismatch, preserving SM signal transmission at 93–96% within this window. This combined approach resolves the pump-signal trade-off and provides a robust, reproducible fabrication protocol for passive combiners targeting high-power fiber laser systems.**

## I. INTRODUCTION

HIGH-POWER, all-fiber lasers and master oscillator power amplifier (MOPA) systems require robust passive components to scale power efficiently while preserving optical beam quality [1], [2], [3]. In these architectures, end-pump ($N$+1)x1 combiners are fundamental for simultaneously launching multimode (MM) pump light into the inner cladding and a core-guided seed signal into the core of an output double-clad fiber (DC fiber) [4], [5], [6]. The tapered fiber bundle (TFB) technique is mainly used to create these structures, with fibers arranged in a glass capillary that ensures symmetry, supports collapse, and maintains mechanical integrity during thermal drawing [1], [4], [7], [8], [9], [10], [11]. In high-brightness MOPA systems, the first amplification stages are particularly critical. Any insertion loss, beam degradation, or parasitic higher-order mode excitation at the pre-amplification stage transfers to booster stages, severely compromising modal stability and inducing transverse modal instabilities [12], [13], [14], [15].

Fabricating ($N$+1)x1 combiners that use single-mode (SM) signal fibers at the input and output ports targeting a standard 125 µm DC fiber cladding imposes a severe physical trade-off when using conventional pure-silica capillaries [5]. Because the refractive index of a standard fused silica capillary matches the core index of standard multimode pump fibers ($\Delta n = 0$), total internal reflection fails at the bundle-capillary interface and pump radiation penetrates into the capillary wall regardless of the taper ratio ($TR = D_{\text{in}}/D_{\text{out}}$) [5]. Consequently, matching the bundle cross-section to the 125 µm boundary requires a substantial $TR$, which controls both signal and pump transmission efficiency [5], [6]. Excessive tapering (high $TR$) reduces the outer capillary diameter to match the 125 µm output cladding, allowing pump light to couple, but shrinks the single-mode core below its guidance threshold, causing rapid, nonlinear mode field diameter (MFD) increase from ~10 µm to 20–45 µm, which induces high splice loss to the untapered DC fiber [1], [16]. Conversely, operating at moderate $TR$s to avoid modal expansion results in an outer capillary diameter exceeding 125 µm. In this regime, unguided pump radiation propagating in the oversized capillary wall falls outside the 125 µm acceptance cross-section of the output fiber and escapes at the splice interface, causing high insertion loss, localized overheating, and restricting fabrication to an impractically narrow $TR$ tolerance margin. Because the MFD increases steeply, small cleaving errors and minor variations of the used heat source severely reduce reproducibility, making conventional pure-silica designs unsuitable for reliable, high-yield manufacturing.

To resolve modal mismatch, thermally expanded core (TEC) techniques have been employed, but typically via offline, multi-stage heating (flame or $CO_2$ laser) prior to bundle assembly [6], [7], [17], [18], [19], [20]. These offline approaches take 30–45 minutes, embrittle the fibers, and lack real-time feedback during final fusion [6], [20]. To address asymmetric bundle geometry, alternative approaches have relied on hollow-tube inserts and chemical etching of the signal fiber, though these are largely restricted to moderate $TR \approx 1.77$, targeting large 400 µm claddings [21]. In parallel, while fluorine-doped capillaries have been utilized to establish

This work was supported by the National Centre for Research and Development under Grant LIDER14/0070/2023. (Corresponding author: Dorota Stachowiak.)

Jakub Bogusławski, Olga Szewczyk, Szymon Matczak, and Dorota Stachowiak are with the Laser & Fiber Electronics Group, Faculty of Electronics, Photonics and Microsystems, Wrocław University of Science and Technology, 50-370 Wrocław, Poland (e-mail: dorota.stachowiak@pwr.edu.pl).

Alicja Szostak is with the Mechanical Engineering and Ship Technology, Gdańsk University of Technology, 80-233 Gdańsk, Poland, and also with the Laser & Fiber Electronics Group, Faculty of Electronics, Photonics and Microsystems, Wrocław University of Science and Technology, 50-370 Wrocław, Poland.

depressed-index barriers ($\Delta n < 0$) [8], [9], [22], [23], [24], existing studies focus exclusively on isolated nominal operating points (e.g., $TR = 1.5$ [6], 1.75 [25], or 2.1 [26]) without evaluating process sensitivity or fabrication tolerances [6], [9], [25], [26], [27]. Although numerical studies on all-pump combiners indicate that lowering the capillary refractive index reduces leakage of high-order pump modes [28], no systematic study has correlated capillary material properties, collapse dynamics, and transmission stability across a continuous sweep of the geometric TR. Furthermore, in our previous pure-silica design, high tapering was required to prevent pump wall leakage, which severely degraded signal transmission without active core expansion. Consequently, the reliable fabrication window was limited to a narrow outer-diameter taper-ratio window ($TR = 2.72 \pm 0.10$) to match the 125 µm output boundary [5].

To address these limitations, in this work we demonstrate an all-dry, etching-free method to resolve the signal-pump trade-off in a monolithic SM-(5+1)x1 power combiner targeting a standard 9/125 µm DC fiber output across a wide, continuous tapering window. We used an 80 µm cladding SM signal fiber to ensure compact bundle geometry and self-centering. Additionally, we replaced the conventional pure-silica capillary with a 0.3 wt% fluorine-doped one, which provided a depressed-index barrier ($\Delta n < 0$) directly around the fused bundle [9], [29]. This barrier suppressed pump leakage under moderate tapering, stabilized pump transmission at 85–88.5% and eliminated the need for excessive tapering. Simultaneously, the signal transmission path remained independent of geometric taper variations by implementing an in-situ TEC process performed directly during fusion splicing. Guided by real-time power monitoring and coherent modal interference principles [12], this in-situ core expansion maintained SM signal transmission above 93% across the optimal internal bundle diameter range of 95–110 µm. Extending our preliminary experimental report [30], we combined BPM and 3D ray-tracing modeling, capillary collapse ratio analysis, full statistical validation, and high-power thermal testing to define the physical regimes governing pure-silica and fluorine-doped architectures and establish reproducible design rules for high-tolerance, low-loss combiners.

## II. COMBINER ARCHITECTURE AND THEORETICAL MODELING

Fig. 1 schematically illustrates the end-pump combiner architecture that was designed, modeled, and fabricated. The component combined five MM pump fibers (operating at 975 nm) and one SM signal feed-through fiber (operating at 1550 nm) into a single passive double-clad (DC) output fiber. The output fiber was a standard 9/125 µm DC fiber (SM-GDF-1550, Coherent; $NA_{\text{core}} = 0.12$, $NA_{\text{clad}} \geq 0.46$), which sets a fixed 125 µm target boundary for coupling the entire fused-bundle waist. Unlike conventional (6+1)x1 architectures based on seven identical 125 µm diameter input fibers, the input bundle here comprised five 105/125 µm MM pump fibers (MM-S105/125-22A, Coherent; $NA = 0.22$) arranged around a single reduced-cladding 9/80 µm SM80 signal fiber (1550B-HP-80, Coherent; $NA = 0.13$).

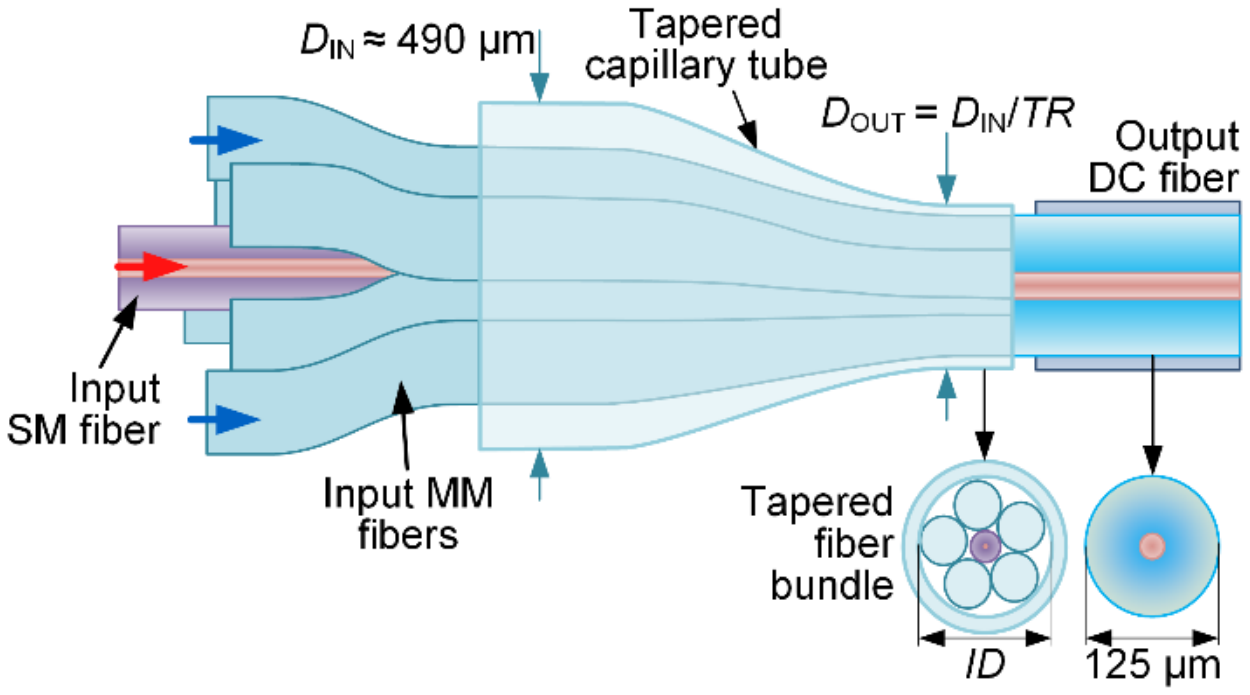

**Fig. 1.** Schematic of the designed SM-(5+1)x1 power combiner, with a cross section of the tapered fiber bundle and output DC fiber. Adapted from [30].

Geometrically, when five identical cylinders of diameter $D = 125$ µm formed a symmetrical closed ring, the interstitial void was approx. 87.6 µm in diameter. The 80 µm cladding signal fiber fitted within this clearance with an intentional margin of roughly 7.6 µm. This structural constraint prevents the signal fiber from migrating toward the bundle's outer boundary, providing deterministic self-centering, and high assembly yield during capillary insertion. Furthermore, the diameter enclosing the (5+1) bundle was approx. 338–345 µm, compared to over 375–400 µm for a standard (6+1) arrangement. This lower initial footprint reduced the required taper ratio from $TR > 3.2$ down to $TR \approx 2.76$, substantially decreasing the degree of core reduction experienced by the signal fiber.

To verify that reducing the number of pump ports to five preserves pump power transfer without brightness-induced radiative leakage, the brightness ratio ($BR$) of the combiner was evaluated [31]:

$$BR = (D_{\text{out}}^2 \cdot NA_{\text{out}}^2)/(N \cdot D_{\text{in}}^2 \cdot NA_{\text{in}}^2), \tag{1}$$

where $D_{\text{out}} = 125$ µm and $NA_{\text{out}} = 0.46$ represent the inner cladding of the output DC fiber, $N = 5$ is the number of pump fibers, and $D_{\text{in}} = 105$ µm and $NA_{\text{in}} = 0.22$ correspond to the core of the input pump fibers. The calculated $BR = 1.11$ satisfies the non-loss condition ($BR \geq 1$) [31], confirming that the output cladding can accept all guided pump modes. In contrast, a conventional (6+1)x1 configuration coupled to the same 125 µm DC fiber has a larger input pump area, reducing the $BR$ to approx. 0.93. Operating at $BR < 1$ violates the brightness conservation criterion and inherently induces geometric leakage losses, regardless of taper quality [4], [7].

To evaluate both SM signal transmission and MM pump propagation in our combiner design, we implemented two complementary numerical modeling approaches. First, for the SM signal feedthrough (normalized frequency parameter $V < 2.405$ [32]), fundamental-mode expansion and core confinement dictate transmission; we analyzed this channel using the beam propagation method (BPM, RSoft BeamPROP). Second, the five MM pump channels guide thousands of transverse spatial modes ($V \approx 74$, core diameter 105 µm, $NA = 0.22$), satisfying the conditions for geometric optics. Because full-vector wave propagation over a cm-long interaction length requires excessive computational resources, we used 3D non-sequential ray tracing (Zemax OpticStudio) to model internal reflections, capillary wall leakage, and geometric aperture coupling into the output fiber.

### *A. Signal transmission analysis*

To evaluate signal degradation during tapering, we analyzed the evolution of the fundamental mode ($LP_{01}$) as a function of the $TR$. The origin of signal degradation lies in the nonlinear expansion of the MFD as the core diameter decreases. For a step-index fiber, the $V$ parameter is defined as [32]:

$$V = (\pi \cdot d_{\text{core}}/\lambda) \cdot NA, \tag{2}$$

where $\lambda$ = 1550 nm, $d_{\text{core}}$ is the reduced core diameter at the tapered waist ($d_{\text{core}}$ = 9.0 µm/TR), and $NA$ = 0.13 for the SM fiber used. At $TR$ = 1, the fiber operates well within the SM regime ($V$ = 2.37), with tight modal confinement and an MFD comparable to the core size. The MFD’s analytical dependence on the $V$-parameter was calculated using the Marcuse approximation [16]:

$$MFD = d_{\text{core}} \cdot (0.65 + 1.619 \cdot V^{-1.5} + 2.879 \cdot V^{-6}). \tag{3}$$

Fig. 2 depicts MFD dependence on core diameter (and corresponding $TR$) for the tapered SM80 signal fiber, compared with the constant MFD of the untapered output DC fiber (blue shaded box). As $TR$ increases, $d_{\text{core}}$ decreases, and the $V$ parameter drops according to (2). Once $V$ drops below 1.0 (corresponding to $d_{\text{core}}$ < 3.8 µm, or $TR$ > 2.4), core confinement becomes weak, and the $V^{-6}$ term in (3) dominates. Consequently, the fundamental mode expands rapidly into the surrounding cladding, causing the MFD to diverge nonlinearly from ~10.3 µm up to 20–45 µm across our experimental tapering range ($TR$ = 3.10 ± 0.68, corresponding to $d_{\text{core}}$ = 2.4–3.7 µm). This causes a serious mode mismatch with the output DC fiber, where the MFD remains at its original value of approx. 10.5 µm. As Fig. 2 shows, within this tapered region, even sub-micron fluctuations in the final core diameter cause large MFD variations, introducing severe transmission drop and process yield loss in conventional fabrication.

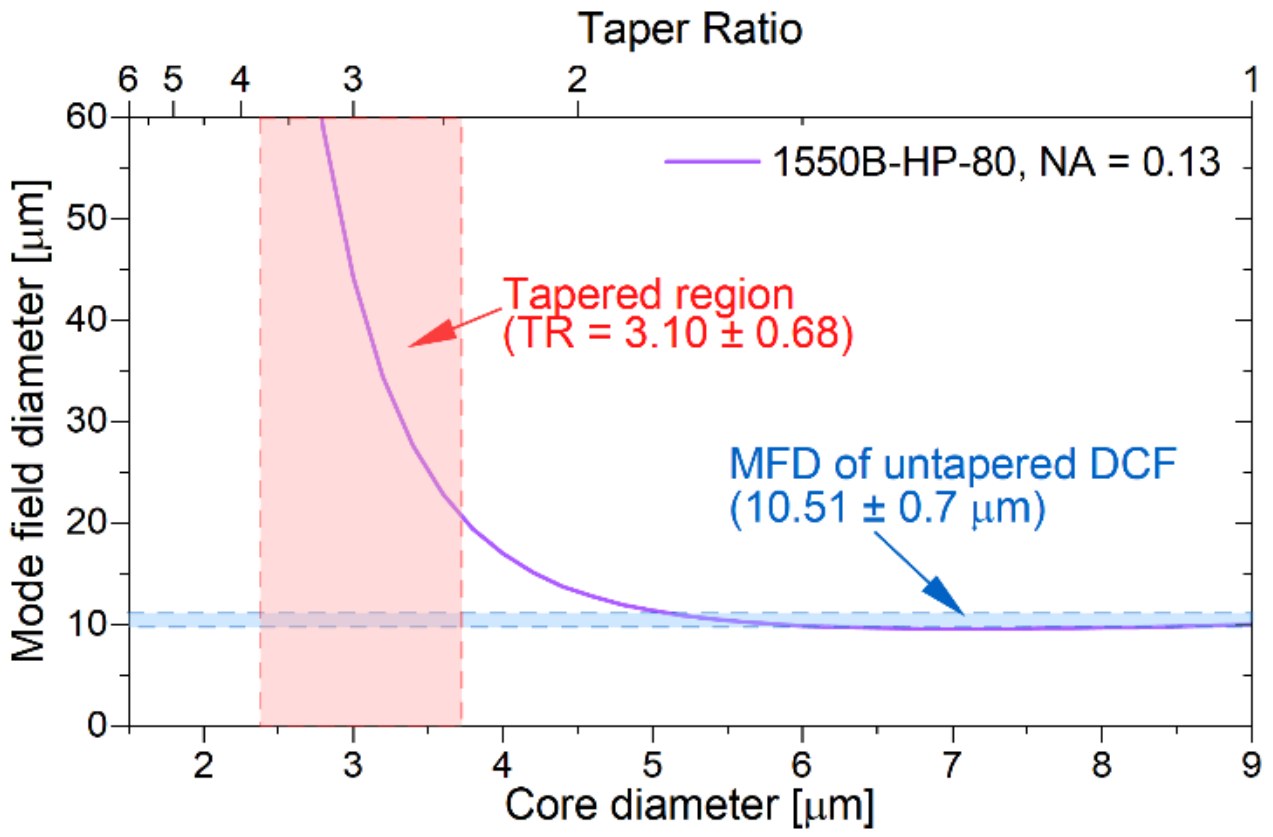

**Fig. 2.** Mode field diameter dependence on the core diameter (and corresponding TR) for the SM80 fiber used in the power combiner design, with the marked MFD of the output DC fiber (blue shaded box) and the experimental tapering range (red shaded region).

To analyze signal transmission loss as a function of the SM fiber $TR$, we performed BPM simulations. To satisfy the adiabaticity criterion and eliminate radiative losses along the down-taper transition [5], [7], [33], [34], we set the taper length to $L$ = 15 mm, as established in our previous work [5]. The simulated 2D-radial structure incorporated a 1 mm untapered input section of 9/80 µm fiber, a linear adiabatic taper of length $L$ = 15 mm down to a waist diameter $D_{\text{waist}}$ = 80 µm/$TR$, a 1 mm straight waist, and a direct connection to a 5 mm segment of the untapered DC fiber (9/125 µm).

In this model, $TR$ and the resulting mode-field mismatch with the output fiber primarily determine the signal insertion loss. To closely reproduce the physical boundary conditions of the fused component, we embedded the central SM fiber within a concentric pure-silica layer representing the surrounding fused MM fibers. This eliminated artificial silica–air total internal reflection at the tapered SM cladding boundary in our model, properly capturing mode expansion and power leakage into the surrounding fused bundle. The launched field was set to the fundamental $LP_{01}$ mode of the SM input fiber (at 1550 nm wavelength). We recorded the transmitted signal power using a monitor of the input fundamental-mode overlap with the DC fiber fundamental mode. Figs. 3(a) and 3(b) show the simulated field distribution and longitudinal transmission for a single structure at $TR$ = 3.1, respectively, whereas Fig. 3(c) plots the transmission into the DC fiber core versus SM80 taper ratio.

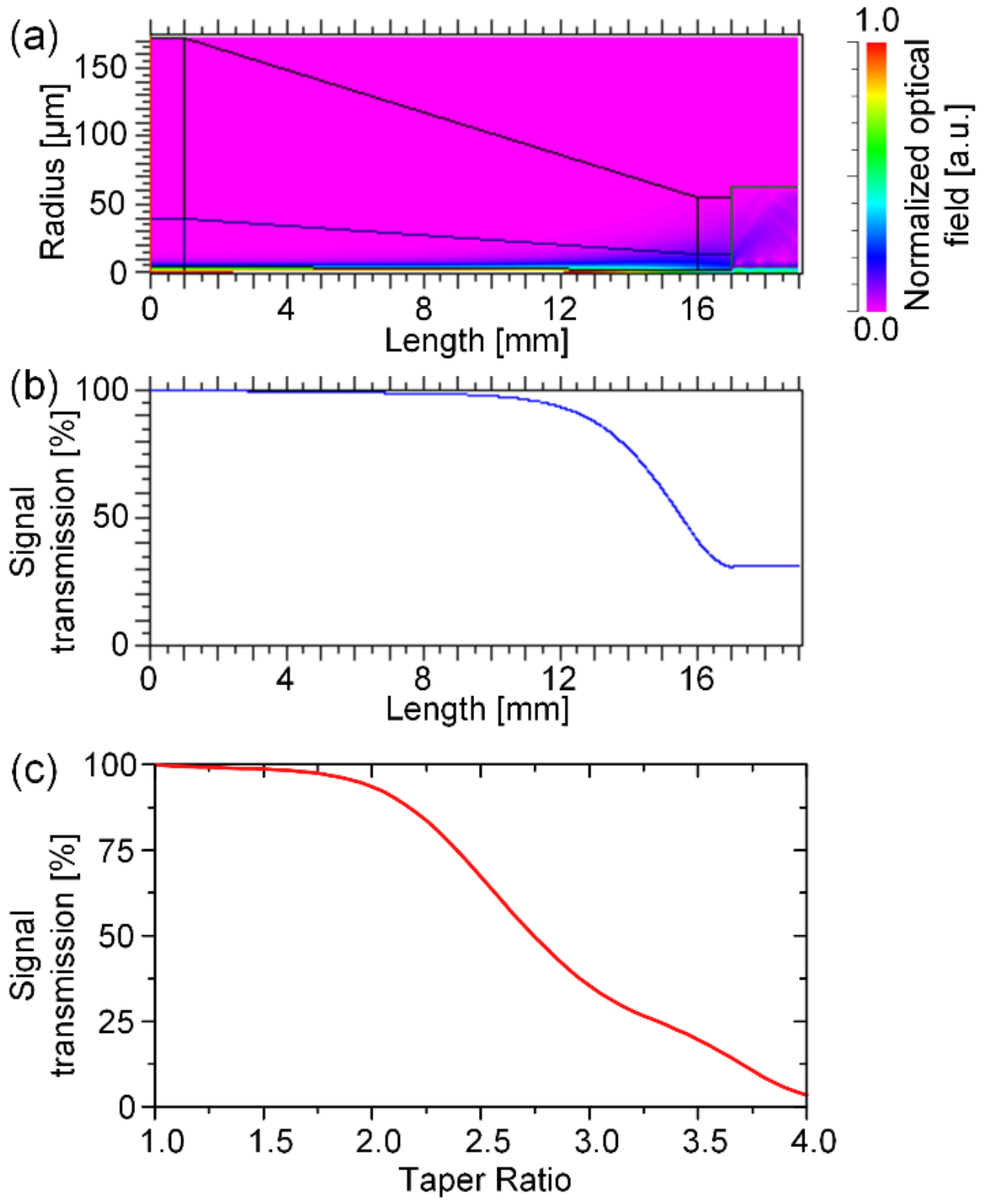

**Fig. 3.** Numerical simulation of 1550 nm fundamental-mode propagation in the structure: (a) normalized optical field distribution and (b) corresponding fundamental-mode transmission along the propagation length at taper ratio TR = 3.1; (c) simulated transmission into the DC fiber core versus taper ratio of the SM80 fiber.

As shown in Fig. 3(c), at $TR$ = 1.0 (corresponding to a direct splice without tapering), the slight core-$NA$ mismatch between the input SM80 fiber ($NA$ = 0.13) and the output DC fiber ($NA$ = 0.12) introduced an insertion loss below 0.05 dB (transmission > 99%). However, as $TR$ advances through the experimental tapering range of $TR$ = 2.4 to 3.8, the rapid expansion of MFD causes the uncompensated transmission to drop monotonically from 74% down to 9% (corresponding to coupling losses of 1.3 dB to 10.4 dB). Tapering across this range without mode-field matching severely degraded signal transmission. Consequently, local core expansion at the splice (through in-situ TEC) is required.

### *B. Pump transmission analysis*

To evaluate pump radiation transmission and identify confinement mechanisms across different capillary compositions, we analyzed pump light propagation along the tapered bundle. Because the (5+1)x1 bundle is rotationally symmetric, the numerical model simulated a representative off-axis MM pump channel (105/125 µm, core $NA$ = 0.22, $n_{\text{core}}$ = 1.4507, $n_{\text{clad}}$ = 1.4336) tapering down along the inner capillary wall toward the central axis. Consistent with the signal transmission simulations, we set the taper length to $L$ = 15 mm (corresponding to a small taper angle of ~0.27°). Shorter tapers increase the taper angle, causing high-order pump rays to exceed the acceptance angle (NA = 0.46) of the output DC fiber after consecutive boundary reflections, whereas L = 15 mm maximizes pump transmission [28], while keeping the component compact. We evaluated only the optical power coupled within the 125 µm inner cladding acceptance area of the output DC fiber ($NA$ = 0.46) at the splice interface. Five capillary materials were verified: pure fused silica ($n$ = 1.4507 at 975 nm) and four fluorine-doped variants at 0.3 wt%, 1.0 wt%, 2.0 wt%, and 3.0 wt% F (refractive indices of 1.4496, 1.4460, 1.4417, and 1.4372, respectively, calculated based on [29]).

Fig. 4 shows the simulated pump transmission versus tapered bundle inner diameter ($ID$ = 85–125 µm) for the evaluated capillary materials. Across the tapering window of ID = 85–100 µm, adding a fluorine dopant clearly increased transmission over pure silica.

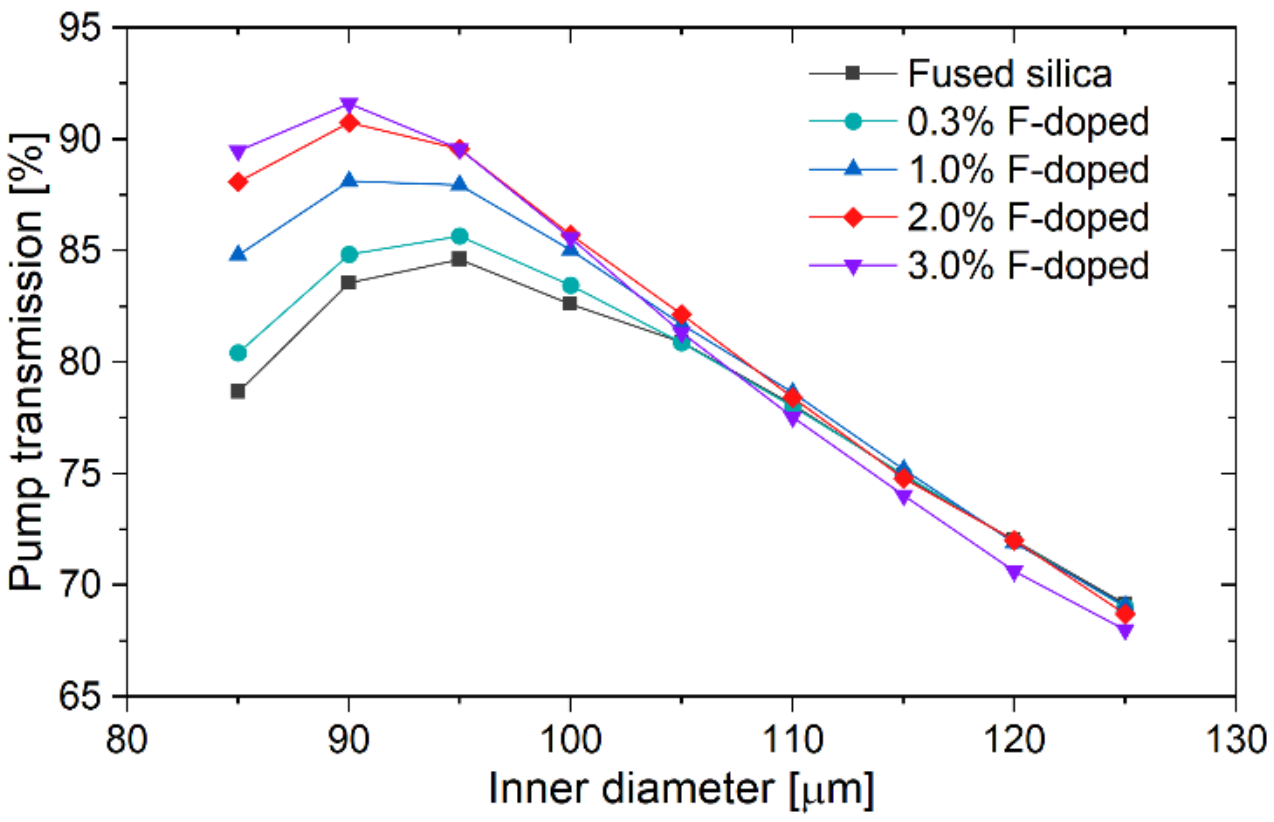

**Fig. 4.** Simulated pump transmission as a function of the tapered bundle inner diameter ($ID$ = 85–125 µm) for pure fused silica and fluorine-doped capillaries (0.3 wt%, 1.0 wt%, 2.0 wt%, and 3.0 wt% F).

In pure silica, the absence of an index contrast at the fiber-capillary interface allowed unguided light to leak into the outer capillary wall, limiting the peak transmission to 84.6%. In contrast, introducing a depressed-index optical barrier established total internal reflection at the inner bundle boundary, suppressing wall penetration and increasing the peak transmission to 85.7% (0.3 wt% F), 88.1% (1.0 wt% F), 90.7% (2.0 wt% F), and 91.5% (3.0 wt% F).

At lower taper ratios ($ID$ > 105 µm), transmission across all evaluated materials converged toward ~68–72%. In this weakly tapered regime, the bundle waist's outer diameter exceeded the output DC fiber's 125 µm acceptance aperture, making geometric aperture clipping the dominant loss mechanism regardless of capillary material. Fluorine doping confined light effectively within the optimal tapering window ($ID$ = 90–100 µm), where the bundle narrows to match the output fiber and suppresses unguided cladding radiation.

## III. FABRICATION AND EXPERIMENTAL CHARACTERIZATION

A detailed description of the fabrication procedure for our pump and signal power combiner design can be found in [5]; here, we explain how to perform this process to minimize the impact of fabrication-system fluctuations on the component transmission characteristics. The first step in the fabrication process is to taper the capillary tube (fused silica CV5070S-100 or fluorine-doped CV5070-F-100, CM Scientific) from its initial $ID/OD$ = 500/700 µm to match its $ID$ to the (5+1) fiber bundle diameter, i.e., 345 µm. Although higher fluorine concentrations further increased simulated transmission, fluorine doping lowers the glass softening temperature relative to pure silica, introducing a thermal mismatch with the pure-silica fibers inside the bundle during tapering [8], [35]. Therefore, we selected the lowest commercially available dopant concentration (0.3 wt% F) to minimize thermal mismatch and experimentally evaluate its optical confinement. Fig. 5(a) shows the diameter profile of an example tapered capillary measured using the Large Diameter Splicing (LDS, 3SAE) system.

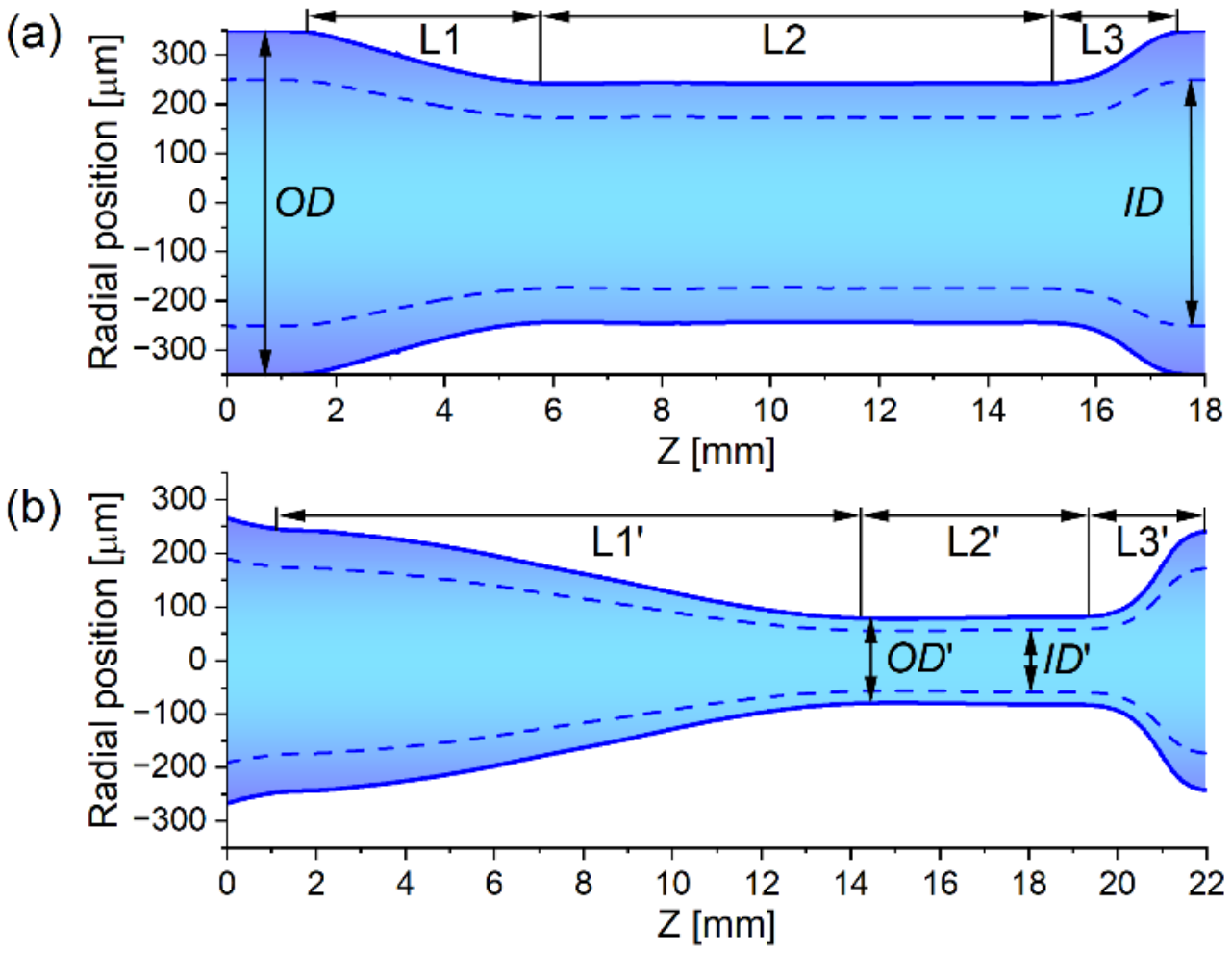

**Fig. 5.** Diameter profiles of (a) tapered empty capillary tube and (b) tapered fiber bundle, i.e., capillary tube filled with input fibers (5x MM and 1x SM).

As in [5], we performed single-direction tapering using the LDS system, in which the stationary three-electrode plasma heat source remained fixed while the fiber structure was pulled through the discharge zone. The taper was formed by moving the left and right fiber holders at different speeds. As the structure was pulled to the left, the right fiber holder advanced at a constant velocity, while the left holder initially moved at the same speed, then accelerated to form the down-taper slope (sections L1 and L1’ in Fig. 5), maintained a maximum velocity to define the waist section (L2 and L2’), and finally decelerated to yield the up-taper transition (L3 and L3’). In a capillary taper profile, section L1 was set to 5 mm, allowing a smooth diameter reduction and preventing a sharp change that could disrupt subsequent fabrication steps. Section L2 was long enough to perform later tapering of a fiber bundle. Section L3 was as short as possible, formed by simply ending the tapering process, since this section was discarded after cleaving.

After tapering the capillary, we filled it with a fiber bundle. We mechanically removed the protective polymer coatings from the five MM fibers and the central SM fiber over a length of approx. 70 mm, followed by conventional cleaning with isopropanol, without requiring any chemical etching or mechanical pre-thinning of the fiber cladding. We spliced the signal SM80 fiber to conventional single-mode fiber (SMF28-e+, connected to the laser diode operating at 1550 nm with an output power of 10 mW). At the SM80 fiber output, we measured the combiner input signal power and used it to calculate transmission. We then placed the fiber bundle in a capillary using a Capillary Speed Loader (CSL, 3SAE). The process included cleaning and lubricating the fiber bundle (with acetone and an ultrasonic cleaner), placing the fiber bundle inside the tapered capillary, and thermally evaporating the remaining acetone using the onboard heater. We note that the last step was crucial: residual acetone will burn off and destroy the structure during tapering.

Fig. 5(b) illustrates the measured profile of the tapered fiber bundle. Following the same kinematic sequence, we extended the down-taper length to L1' ≈ 15 mm to maintain adiabaticity, while the waist L2' ≈ 5 mm provided enough length for multiple cleaving and splicing attempts.

After tapering the fiber bundle as shown in Fig. 5(b), we precisely cleaved it with the LDS system's internal cleaver, using structure tensioning and a piezo diamond blade. The cleave was made to the right of the waist (L2’), preserving the long L1’ section and most of L2’. For efficient splicing to the DC output fiber, the cleave angle must be below 0.5° to avoid angular-misalignment losses, which increase sharply at enlarged MFD [7].

Fig. 6 shows representative end faces of cleaved fiber bundles and their splices to the DC output fiber at two different tapered *ID*s. For the structure with the smallest *ID* (86 µm; Fig. 6(a) and (b)), the *OD* matched the 125 µm diameter of the DC fiber; however, when the *ID* matched the DC fiber diameter (124 µm; Fig. 6(c) and (d)), the capillary *OD* was significantly larger.

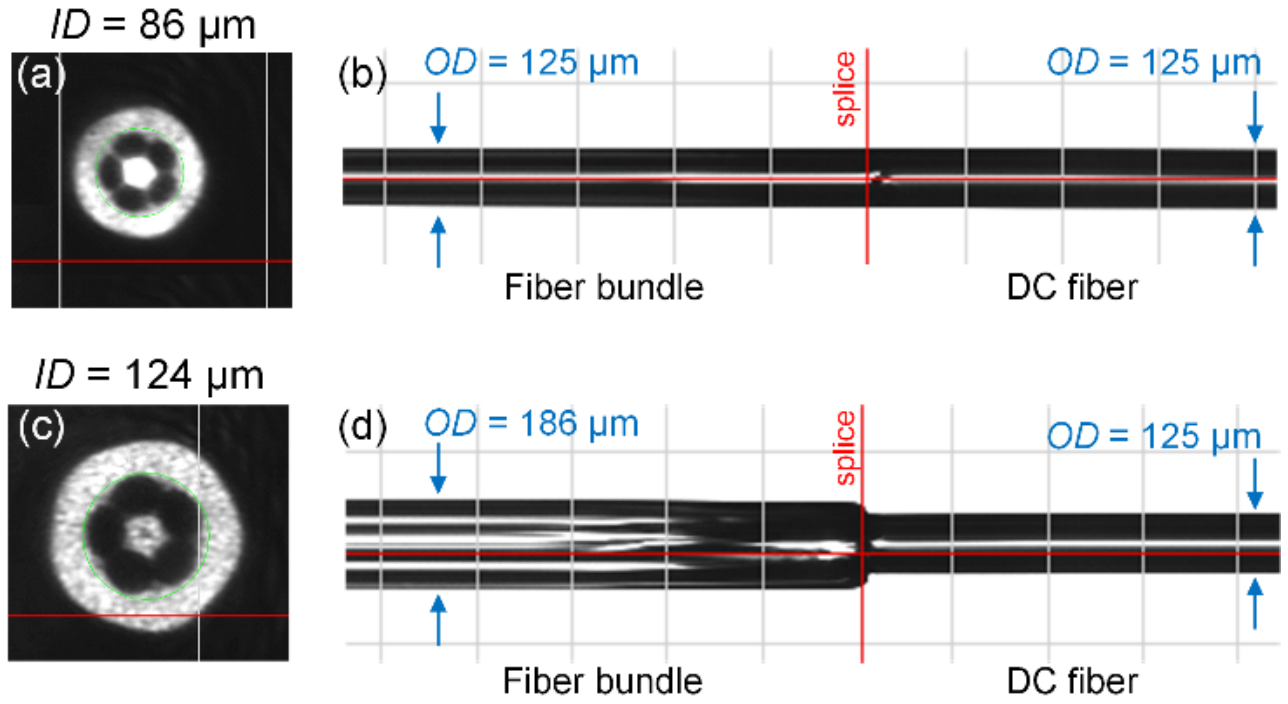

**Fig. 6.** Example end-face of a cleaved fiber bundle and its splice with output DC fiber for measured *ID*: (a, b) 86 µm and (c, d) 124 µm.

The capillary wall thickness determines the total outer diameter (*OD*) of the tapered bundle relative to the 125 µm output DC fiber and controls the fraction of wall-guided pump light clipped at the splice interface. In pure fused-silica capillaries, wall leakage causes power loss to the surrounding air and heats the output fiber's polymer coating, whereas fluorine doping reduces this effect via a depressed-index barrier. We analyzed the capillary collapse ratio (CCR), defined as the post-tapering $OD/ID$ ratio (relative to the initial capillary ratio of $OD/ID = 700/500 = 1.4$) after the two-step tapering process (first: empty capillary tube; second: capillary filled with fibers). Fig. 7 presents the CCR results for both pure fused silica and fluorine-doped fused silica capillaries at $TR = 3.1 \pm 0.68$, corresponding to a tapered bundle *ID* ranging from 84 to 124 µm.

Fluorine doping lowers the glass softening point and viscosity relative to pure silica [8], [35]. Consequently, during thermal tapering, the lower-viscosity fluorine-doped capillary offered less resistance to inward radial collapse, yielding a higher mean collapse ratio (CCR = $1.47 \pm 0.07$) and a thicker wall than the higher-viscosity pure fused silica tube (CCR = $1.39 \pm 0.08$). Importantly, CCR was not constant for either material, likely due to subtle run-to-run variations in thermal delivery, longitudinal tension, and initial capillary tolerances.

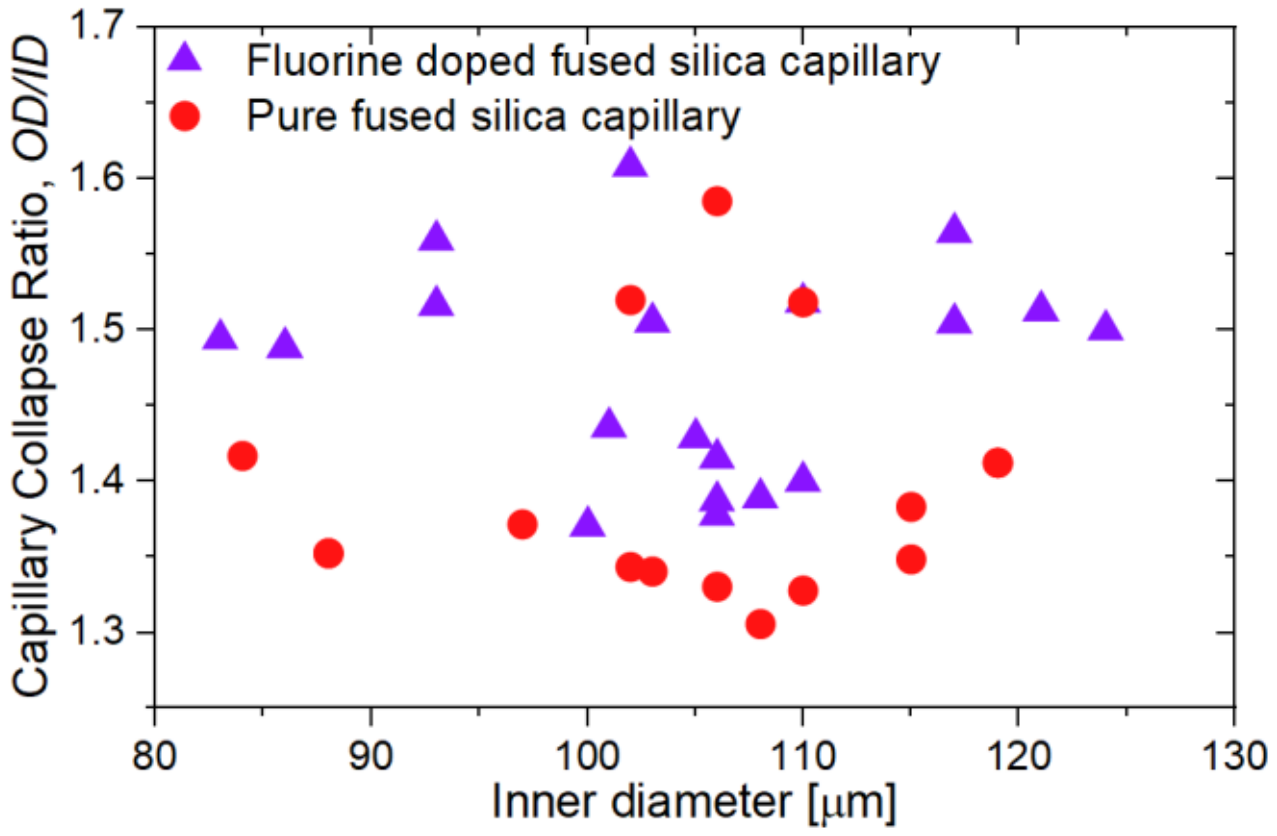

**Fig. 7.** Capillary collapse ratio vs. inner diameter (*ID*) of the tapered fiber bundle.

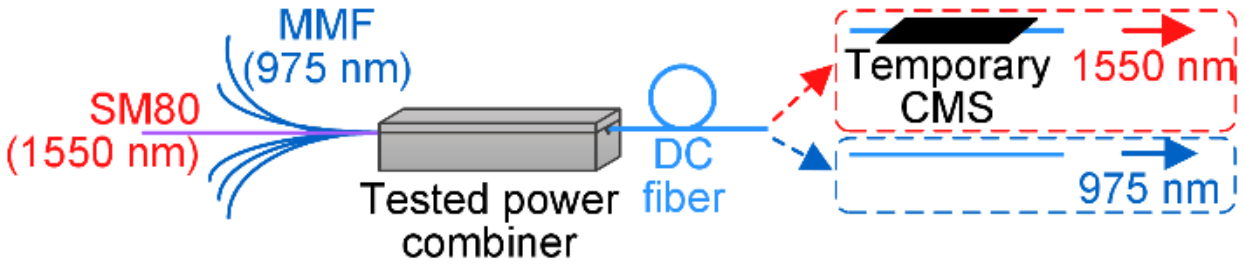

**Fig. 8.** Scheme of the two-step combiner characterization setup.

While automated fiber processing systems allow direct monitoring of the *OD*, the fluctuating CCR means that controlling the tapering process solely via *OD* introduces substantial uncertainty into the internal fiber taper ratio. Thus, we used the tapered bundle’s post-cleave inner diameter (*ID*; Fig. 6(a), (c)) as the definitive metric because it determines the embedded signal and pump cores’ actual cross-section.

We conducted signal and pump characterization using the configuration outlined in Fig. 8. Signal transmission was monitored in real time during the splicing sequence. To ensure that the power meter recorded exclusively the 1550 nm signal power coupled into the fundamental mode of the output DC fiber, a 10 cm temporary cladding mode stripper (CMS) was positioned at the far end of the ~5 m DC fiber pigtail, directly before the power meter. We implemented the CMS by stripping the polymer DC fiber coating and applying high-index absorbing tape.

The initial fusion splice sequence employed the standard arc power (AP) calibrated for 125 µm silica fibers, combined with an extended pre-fuse duration (to uniformly soften both the dissimilar bundle facet and the DC fiber), a controlled overlap motion, and a main heating cycle. Direct beam profile measurements of the cleaved bundle waist revealed that the actual SM MFD remained between 15.5 µm and 19.5 µm across the investigated taper range (e.g., 15.7 µm at $TR = 2.86$), significantly below the 20–45 µm expansion predicted by the step-index model in Fig. 2. Because of this smaller initial MFD and partial core expansion induced during the main fusion cycle itself, the initial signal transmission after the first fusion cycle already reached 70–80%, exceeding the uncompensated simulation baseline in Fig. 3(c). This provided a stable starting point for subsequent in-situ TEC optimization. To further increase transmission, sequential post-fusion arc discharges (re-arcs) of controlled duration were applied at a slightly reduced arc power. Operating the core expansion at lower thermal power proved to be critical: excessive discharge power induced high thermal gradients and localized glass vaporization (leading to structural distortion and microbubble defects), while lower arc power enabled smooth, controllable thermal diffusion of germanium within the signal core [17], [20]. We logged output power continuously throughout the re-arc cycles and terminated the process immediately upon signal saturation (93–96% transmission) or when a power drop indicated that the optimal mode-matching condition had been exceeded.

After optimizing signal transmission, we recoated the splice and packaged it in an aluminum housing. We then removed the temporary CMS from the DC fiber pigtail to enable unobstructed characterization of total pump transmission in the inner cladding. Fig. 9 summarizes the measured signal and pump transmissions across the fabrication sweep (mean *ID* ranging from 85 to 120 µm) for combiners fabricated with pure fused silica and 0.3 wt% fluorine-doped capillaries, where each data point represents the average of at least four independently fabricated components. For the signal channel (1550 nm), in-situ adaptive TEC treatment reliably maintained transmission above 90% (reaching 93–96% once optimal mode-matching was obtained) across the entire investigated taper window for both capillary types. For the pump channels (975 nm, measured at 1 W launched per port), pure silica combiners showed an efficiency drop from ~91% at $ID \approx 86$ µm to ~79% for $ID > 100$ µm, with pronounced run-to-run standard deviations. In contrast, the 0.3 wt% fluorine-doped combiners demonstrated stable pump transmission within 85–88.5% across an optimal window of mean $ID$ = 95–110 µm, closely matching the simulated efficiency ceiling (85.7% in Fig. 4) while markedly reducing run-to-run scatter compared to pure silica. Furthermore, we evaluated selected packaged combiners under 10 W per-port continuous-wave pump loading to verify power handling; the optimal 0.3 wt% F component ($ID \approx 110$ µm) maintained stable transmission, with an infrared thermal camera recording a steady-state housing temperature of 29.1°C.

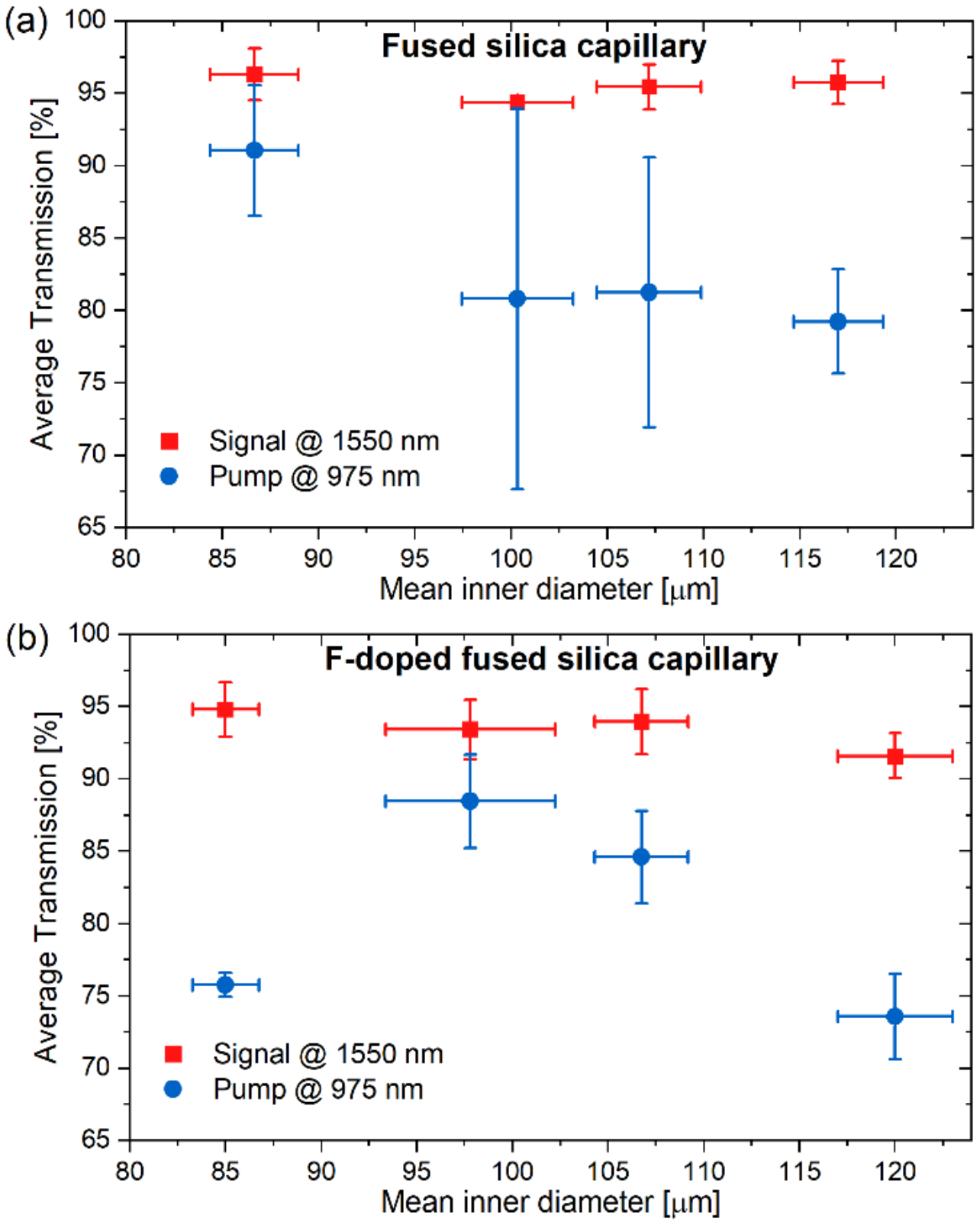

**Fig. 9.** Measured signal (1550 nm) and pump (975 nm) transmission efficiency as a function of the mean tapered bundle inner diameter (ID) for combiners fabricated with: (a) pure fused silica capillaries, and (b) 0.3 wt% fluorine-doped capillaries. For each component, the pump transmission is calculated as the average across all five input pump ports. Data points and error bars represent the mean values and standard deviations obtained from at least four independently fabricated combiners per geometric point.

## IV. Discussion

A comparison between the numerical BeamPROP model and experimental data revealed that the simulation represented a conservative, worst-case scenario for signal degradation. The simplified model assumed an abrupt step-index profile where the core dimensions scaled strictly geometrically ($d_{\text{core}}/TR$), predicting severe MFD enlargement exceeding 25–30 µm and transmission drops below 30% for $TR > 3.0$. In practice, this reduced modal expansion was attributed to early germanium pre-diffusion initiated by the extended thermal exposure during the TFB process prior to splicing. This thermal pre-diffusion transformed the abrupt step-index boundary into a smooth, graded-index profile [36], [37], maintaining optical field confinement and restricting the SM80 MFD to below 20 µm across the entire $TR$ range. Beam profile measurements on cleaved test waists verified this behavior (e.g., MFD = 15.7 µm at $TR = 2.86$). Because the MFD at the bundle–DC fiber splice interface remained below 20 µm, the in-situ TEC sequence only needed to bridge a moderate modal mismatch down to the ~10.5 µm DC fiber MFD. This explained why an adaptive sequence of low-power re-arc discharges, applied iteratively based on initial splice quality, consistently improved signal transmission to 93–96%. Beyond matching the MFDs, applied re-arcs also mitigated minor transverse core offsets at the splice interface without inducing structural taper deformation [38].

The capillary material fundamentally dictated pump confinement across the tapering window. In pure fused silica assemblies, because there is no refractive index contrast at the bundle–capillary interface (Section II.B), pump rays were not confined to the inner bundle and also propagated within the tapered capillary wall. For bundle dimensions with mean $ID > 100$ µm, the capillary outer diameter exceeded the 125 µm acceptance aperture of the output DC fiber, clipping the power guided in the capillary wall at the splice interface. This geometric aperture clipping accounted for both the simulated efficiency floor of ~69% (Fig. 4) and the measured drop to ~79% with large run-to-run standard deviations (Fig. 9a). In contrast, the 0.3 wt% fluorine-doped capillary introduced a depressed-index optical barrier ($\Delta n < 0$) directly at the bundle boundary. Although the lower viscosity of fluorine-doped glass yielded a higher collapse ratio and a thicker outer wall (CCR up to 1.6, Fig. 7), total internal reflection confined pump radiation within the inner bundle. Across the experimental optimal window of mean $ID$ = 95–110 µm, this barrier improved pump confinement within the fiber bundle and suppressed leakage into the capillary wall, yielding a stable experimental transmission range of 85–88.5% that closely aligned with the simulated peak of 85.7%. Furthermore, while numerical sweeps evaluated up to 3.0 wt% F (increasing the theoretical peak to 91.5%), the experimental results confirmed that 0.3 wt% F provides a sufficient index step to confine pump rays, eliminating the thermal mismatch and processing complexities of higher dopant concentrations. Because even 0.3 wt% F measurably increased capillary collapse (mean CCR = 1.47 vs. 1.39 for pure silica), using higher dopant concentrations would further reduce glass viscosity and exacerbate thermal mismatch with the pure-silica fibers during tapering and cleaving for only a modest theoretical efficiency gain.

A notable feature in the experimental data was the opposite trend in pump transmission behavior at higher taper ratios ($ID \approx 85$ µm). For pure silica combiners, operating at mean $ID = 86.6$ µm yielded high pump transmission (~91%), because the low collapse ratio (CCR $\approx$ 1.38) produced an outer bundle diameter that closely matched the 125 µm DC fiber cladding boundary ($OD \approx$ 121–123 µm), allowing rays in the capillary wall to enter the output fiber. However, this configuration provides extremely small fabrication margin: minor diameter fluctuations during tapering shift the structure into the high-loss regime ($ID > 100$ µm). Additionally, pump guidance in the outer capillary wall creates severe thermal degradation risks for the low-index polymer coating at the splice interface. Conversely, in the fluorine-doped architecture, pump light was strictly confined inside the bundle core area ($ID$). Tapering to $ID \approx 85$ µm forced the local $NA$ of high-order pump rays to exceed the DC fiber cladding acceptance limit ($NA = 0.46$), leading to brightness-induced NA clipping and reducing pump transmission to ~76%. Therefore, the fluorine-doped capillary's main advantage emerged in the moderate tapering regime (mean $ID$ = 95–110 µm): the pump $NA$ stayed safely below the 0.46 acceptance threshold while capillary wall penetration was suppressed, decoupling transmission efficiency from outer geometry and collapse variations.

Finally, combining the fluorine-doped optical barrier with in-situ adaptive core expansion substantially improves fabrication tolerance and process repeatability. While signal transmission decoupled from geometric core reduction and remained above 90% across the entire ID = 85–120 µm range, pump confinement defined the overall operating window. The 0.3 wt% F capillary provided stable 85–88.5% pump transfer across mean $ID$ = 95–110 µm, yielding a robust fabrication tolerance margin of approximately 15 µm in bundle inner diameter. This relieved the requirement for sub-micron cleaving precision and makes the overall combiner manufacturing process resilient to routine arc fluctuations, electrode aging, and capillary dimensional tolerances.

## V. Conclusion

We have demonstrated an all-fiber SM-(5+1)x1 pump and signal combiner targeting a standard 125 µm DC fiber output that successfully resolves the long-standing trade-off between pump wall leakage and signal mode enlargement. By combining an 80 µm cladding SM input signal fiber, a 0.3 wt% fluorine-doped depressed-index capillary, and an in-situ TEC procedure, we achieved simultaneous pump transmission of 85–88.5% and SM signal transmission of 93–96%. Importantly, these results were obtained in a purely thermal, chemical-free process. The depressed-index barrier isolated pump radiation from the outer capillary wall, securing a stable pump transmission window for bundle inner diameters between 95 and 110 µm. Simultaneously, the adaptive arc treatment decoupled fundamental-mode signal transmission from geometric core reduction across the entire investigated range ($ID$ = 85–120 µm, $TR = 3.10 \pm 0.68$). This approach eliminated the need for sub-micron geometric tolerances at the bundle waist, providing a robust fabrication protocol for high-power fiber laser architectures and MOPA pre-amplifiers that require strict modal purity.

**Jakub Bogusławski** received the Ph.D. degree from the Wrocław University of Science and Technology (WUST), Wrocław, Poland, in 2018. He held a postdoctoral position at the International Centre for Translational Eye Research, Warsaw, Poland, including research visits to the University of California, Irvine, USA. He is currently an Assistant Professor at the Faculty of Electronics, Photonics and Microsystems, WUST. His research interests include ultrafast fiber lasers and their applications in biophotonics and advanced optical imaging.

**Olga Szewczyk** received the Ph.D. degree from the Wrocław University of Science and Technology (WUST), Wrocław, Poland, in 2024. She worked as an Assistant Professor at the Faculty of Electronics, Photonics and Microsystems, WUST, until 2025. From March 2025 to February 2026, she worked as an R&D Engineer at Corning, Poland. Since March 2026, she has been working as a Photonics Engineer at DAS Photonics, where she is involved in the development of laser sources for defense and space applications.

**Alicja Szostak** received the B.Sc. and M.Sc. degrees in applied physics from the Gdańsk University of Technology, Gdańsk, Poland, in 2025 and 2026, respectively, where she is currently working toward the Ph.D. degree in optical methods of guided waves monitoring with the Faculty of Mechanical Engineering and Ship Technology. Her research interests include fiber-optic sensors and non-destructive testing. In particular, her research focuses on optical methods for monitoring guided waves and their applications in structural health monitoring.

**Szymon Matczak** received the B.Sc. degree in mechatronics and the M.Sc. degree in electronics and telecommunications in 2021 and 2022, respectively from the Wrocław University of Science and Technology, Wrocław, Poland, where he is currently working toward the Ph.D. degree in designing and manufacturing fiber optics components for lasers and optical amplifiers with the Faculty of Electronics, Photonics and Microsystems. His research interests include the design, development, and fabrication of fiber-optic components. In particular, his research focuses on fiber-optic microlenses and their applications in nonlinear optical systems.

**Dorota Stachowiak** received the B.S., M.S., and Ph.D. degrees from Wroclaw University of Science and Technology (WUST), Wroclaw, Poland, in 2011, 2012, and 2017, respectively. From 2015 to 2019, she was with the PORT Polish Center for Technology Development as a Process and Research Engineer. In 2019, she returned to WUST, where she is currently an Assistant Professor with the Faculty of Electronics, Photonics and Microsystems. Her research interests include fiber laser technology and developing specialized fiber optic components, including pump and signal combiners, mode field adapters, and fiber microlenses.